\documentclass[a4paper,11pt]{article}
\usepackage{jinstpub} 
\usepackage{lineno}

\usepackage{subcaption}
\usepackage{siunitx}
\proceeding{27$^{\text{th}}$ International Workshop on Radiation Imaging Detectors\\
28 June to 2 July 2026\\
Ghent, Belgium}

\title{\boldmath Design of an adaptative readout prototype for monolithic CMOS trackers at LHCb}

\author[1]{M. Cherif\note{Corresponding author.},}

\author{B. Audurier, Y. Degerli, C. Flouzat, F. Guilloux and S. Panebianco}

\affiliation{IRFU, CEA, Universit\'{e} Paris-Saclay, F-91191 Gif-sur-Yvette, France}

\emailAdd{mostafa.cherif@cea.fr}

\abstract{With the High Luminosity LHC (HL-LHC) upgrade scheduled for 2030, a major upgrade of the LHCb experiment is planned to adapt to the harsh environment expected with the increased pile-up, as the number of interactions per bunch crossing will increase six-fold. At the Upstream Pixel (UP) tracking station, the high pixel granularity and the higher particle density at HL-LHC will considerably inflate the data rate generated by the sensors. To fulfill LHCb's design requirements, a data reduction method must be implemented directly at the sensor level.\\ In this work, we discuss the implementation of a demonstrator for an improved readout architecture with a lossless data format for pixel tracking detectors subject to high particle rates. This new architecture introduces a timestamp sharing stage, allowing our data format to reduce the redundancy of this information. Our data and readout simulations for UP in LHCb's Upgrade II show that our method can meet the challenging data throughput conditions at UP in the Run 5 of LHCb, where hit rates can go up to 91.2 MHz/cm$^2$.\\ Our designed architecture prototype targets the LF150 technology node for submission in June 2026. The chip, named BIG, for BxId Grouping, should respect the design requirements of UP. Its surface and power usage are minimized while allowing for lossless readout from a datapath representing our complete architecture.}


\begin{document}
\maketitle
\flushbottom

\section{Introduction}
\label{sec:intro}
The Large Hadron Collider beauty (LHCb) is a single-arm spectrometer optimized for heavy flavour physics at the Large Hadron Collider (LHC). The LHC accelerator is scheduled to be upgraded to deliver instantaneous luminosities of \qty{1.0e34}{cm^{-2} s^{-1}} at LHCb, a five-fold increase from the current LHC. The LHCb Upgrade II should allow it to fully exploit the physics potential of the High Luminosity LHC. This relies on key detector innovations to sustain high radiation and precisely probe heavy flavour physics observables. 
Monolithic active pixel sensors (MAPS) have been chosen for the Upstream Pixel (UP) sub-detector, as they offer high spatial resolution as well as high detection efficiency, low material budget and high radiation hardness \cite{LHCb-TDR-023}.

The six-fold multiplication of the pile-up in LHCb will increase the particle rate at the UP's most central sensors, where nominal particle rates will reach \qty{40}{MHz\per cm^2}. A \qty{100}{\%} safety margin is added in the UP design requirements, to take into account end-of-life noise rate in the sensor, effects related to fixed gas targets or any additional uncertainties. When taking into account cluster formation, the pixel hit rate would exceed 91 MHz/cm$^2$ at the hottest sensors and on-chip data reduction will be needed to read out this information.

\begin{figure}[htbp]
    \centering
    \includegraphics[width=0.48\linewidth, trim = {1.1cm 2cm 30.6cm 6.5cm}, clip]{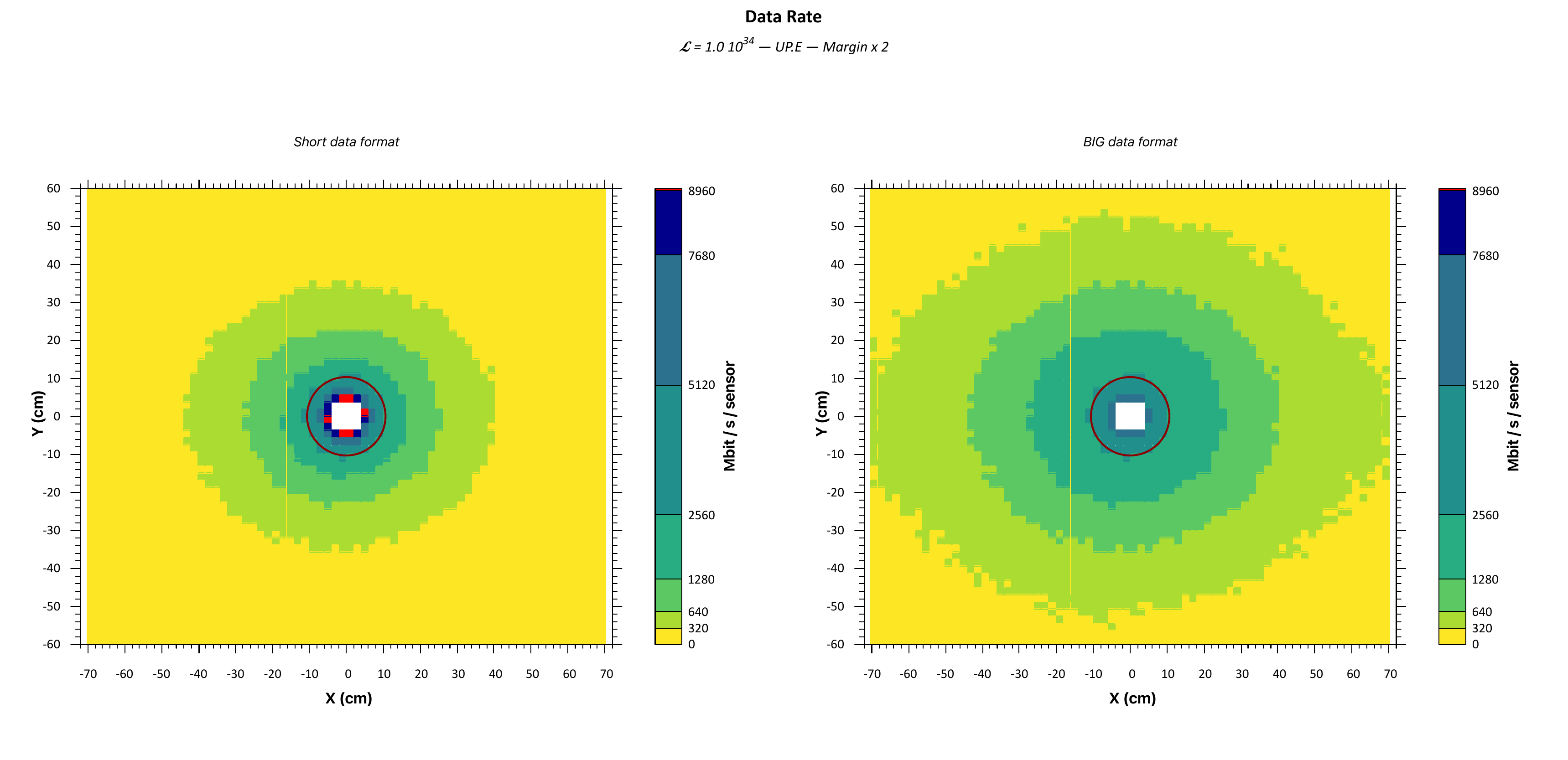}
    \vspace{-5pt}\caption{Data rate at the maximal hit rate at UP's first layer, with the short data format, which requires 32b per hit, for a luminosity of $\mathcal{L} = 1.0~\cdot~10^{34}~\text{cm}^{-2}\text{s}^{-1}$. The maximum allowed output is $8.96~\text{Gb}/\text{s}$, corresponding to $7$ links, which is exceeded or reached by sensors in the central area (circled above).}
    \label{fig:short}
\end{figure}

Methods relying on data filtering \cite{Yoo2024} or clusterisation \cite{Poikela2015, Bassi2023} exist but aren't adequate for the HV-CMOS sensor technology intended for UP \cite{Hugging2025}. Other efforts developed for the Mighty Tracker manage to cut the data format length down from 64b per hit to 32b \cite{Scherl2024}. We will subsequently refer to these two data formats respectively as "long" and "short". However, this compression isn't enough for the UP (see figure~\ref{fig:short}), where the hottest sensors would receive more than $9$ hits per bunch crossing (BX), exceeding the maximum allowed output bandwidth and leading to data losses.

This paper focuses on the design and implementation of an on-chip data reduction method for monolithic CMOS trackers at LHCb. We start by developing a data simulation framework, then propose an adapted data format. We explain our readout architecture design choices and present the results of our physical implementation.

\section{Data simulations}
\label{sec:datasets}

To study the expected hits in the UP's hottest sensors, we start by simulating the particle track distribution, with 5000 minimum bias p-p colliding events in Pythia \cite{Sjostrand2008} and Geant4 \cite{Geant4}, using the FTDR \cite{LHCb-TDR-023} detector geometry. The inferred particle position and angle distributions near the beam-pipe are then fitted. This fit is used to create a dataset of \num{100000} bunch crossing events with adjustable particle rates.

The detector response mostly depends on the in-pixel electric field. This is publicly unavailable information, but using educated guesses on the doping profiles of the sensitive areas and our knowledge of their biasing can get us realistic electrostatic fields \cite{Wennlof2024} through Technology Computer Aided Design (TCAD) simulations with the open-source tool DEVSIM \cite{DEVSIM}.

\begin{figure}[htbp]
    \centering
    \includegraphics[width=0.5\linewidth, trim = {0 0.3cm 0 1.4cm}, clip]{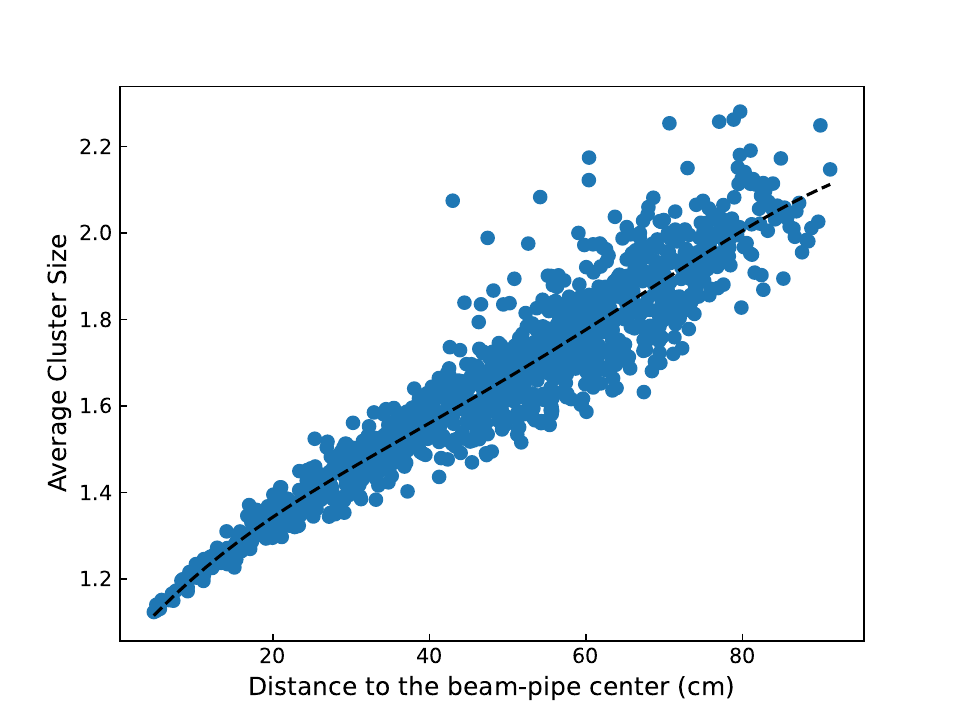}%
    \vspace{-2pt}\includegraphics[height=0.322\linewidth, width=0.345\linewidth, trim = {0 0cm 0 2.6cm}, clip]{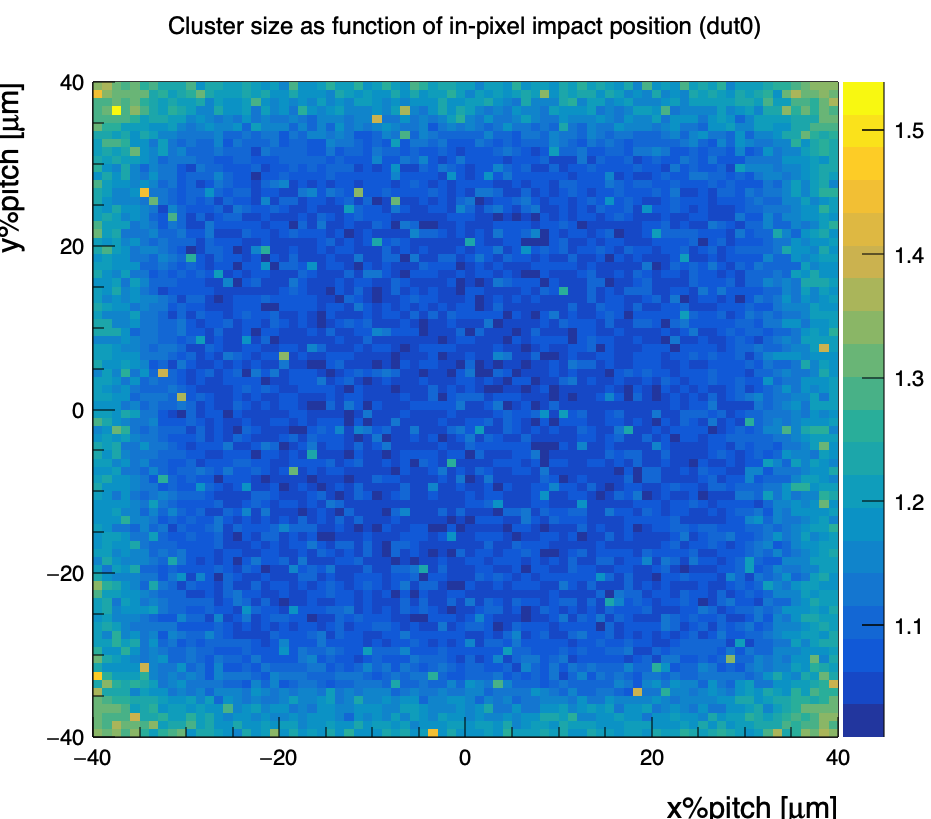}
    \vspace{-4pt}\caption{On the left, average cluster size as a function of the radial distance from the beam-pipe center obtained with AllPix Squared simulations of RadPix. Each point represents one of the sensors in a quarter of the first Upstream Pixel plane. The most central sensor has an average cluster size of 1.14 $\pm~0.03$, while the furthest reach a maximum value of 2.2 $\pm~0.07$. On the right, average cluster size depending on particle hit position in pixel, at a normal incidence angle, simulated with AllPix Squared for RadPix.}
    \label{fig:cluster}
\end{figure}

By leveraging the state-of-the-art tools described above, we can run the modular framework offered by AllPix Squared \cite{Spannagel2018} to simulate charge carrier propagation, collection and digitization in UP candidate sensors, in particular for the RadPix sensor. 
This is especially useful to study the cluster formation in the UP sensors (see figure \ref{fig:cluster}). We verify our detector response simulations by reproducing testbeam characterizations of both LV- and HV-CMOS sensors and comparing our results with the testbeam data. The average cluster size error is below 3 \% in our simulations, and the cluster shapes at varying incident angles follow the testbeam results.


To complete our data simulations, we produce a behavioural datapath simulation. This mimics the peripheral electronics of the sensor, in particular the synchronous First-In First-Out (FIFO) structures, the Finite State Machines (FSM) and the multiplexers inside it. To confirm our simulations, we successfully reproduce the MightyPix readout datapath verifications \cite{Scherl2024} by using this methodology.\\
Our data simulation framework will allow us to modify and dimension the submodules of our proposed readout datapath.

\section{Compact data format and challenges}
\label{sec:format}

The low spatial correlations between hit positions at the sensor level, due to the small average cluster size at the hottest sensors, reduces the efficiency of the cluster-based approaches described in section~\ref{sec:intro}. However, the high redundancy of the timestamp information in the short data format can and should be reduced, especially at the high hit rates in the center of UP.

With HV-CMOS MAPS, using time-over-threshold (ToT) information as weighting for better position estimation has very little impact (< 0.12~\textmu m) on the residuals in central sensors, due to the small cluster size there. ToT could also be used to recognize two clusters merging, but due to the small clusters size in HV-CMOS MAPS, this is extremely rare. Last but not least, the ToT could be used for time-walk correction, but recent development in front-end electronics means we can achieve \qty{>99}{\%} in-time efficiency at the high radiation environments of LHCb Upgrade II without any time-walk correction. It is also possible to implement this correction directly on-chip. Therefore, the ToT is removed from our compact data format and we dedicate another readout mode for front-end debugging which will include ToT.

\begin{figure}[htbp]
    \centering
    \includegraphics[width=0.7\linewidth]{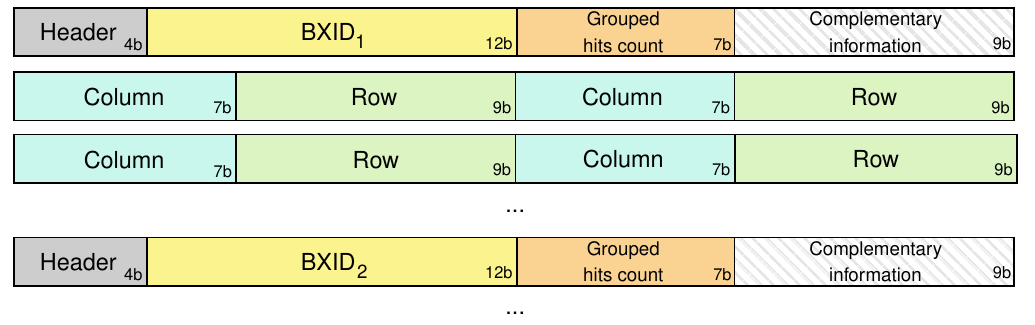}
    \vspace{-7pt}\caption{Proposed BXID sharing data format. The BXID refers to the ToA quantised in 25ns steps. Information such as the chip ID or error correction bits can be added to the trailing bits of the header word.}
    \label{fig:bxid_sharing}
\end{figure}

Our proposed data format (see figure \ref{fig:bxid_sharing}) relies on timestamp sharing, by adding a 32b header including the bunch crossing ID (BXID), the number of hits with this ToA, and other useful information or error correction bits, we can then list all the 16b coordinates of pixels that have been activated during this BX. This removes the redundancy of BXID in previous formats while keeping a lossless data stream in terms of physical observables. The addition of heading bits and complementary information in the header word (in what follows we call a word a sequence of 32b) makes this format easily decodable in the LHCb backend.

\begin{figure}[htbp]
    \begin{subfigure}[t]{0.52\textwidth}
    \centering
    \includegraphics[width=\linewidth, trim = {0 0.5cm 12cm 0}, clip]{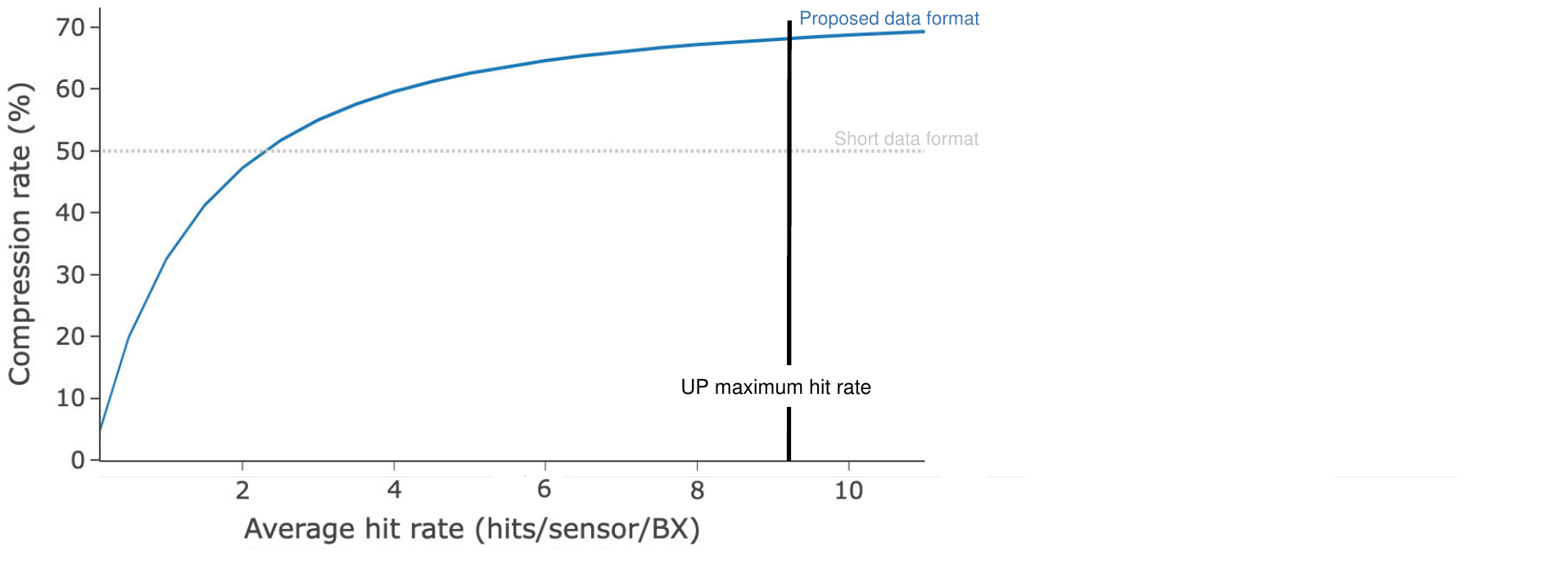}
    \caption{}
    \label{fig:compression-a}
    \end{subfigure}
    \begin{subfigure}[t]{0.48\textwidth}
    \centering
    \includegraphics[width=\linewidth, trim = {0 0.9cm 0 3.3cm}, clip]{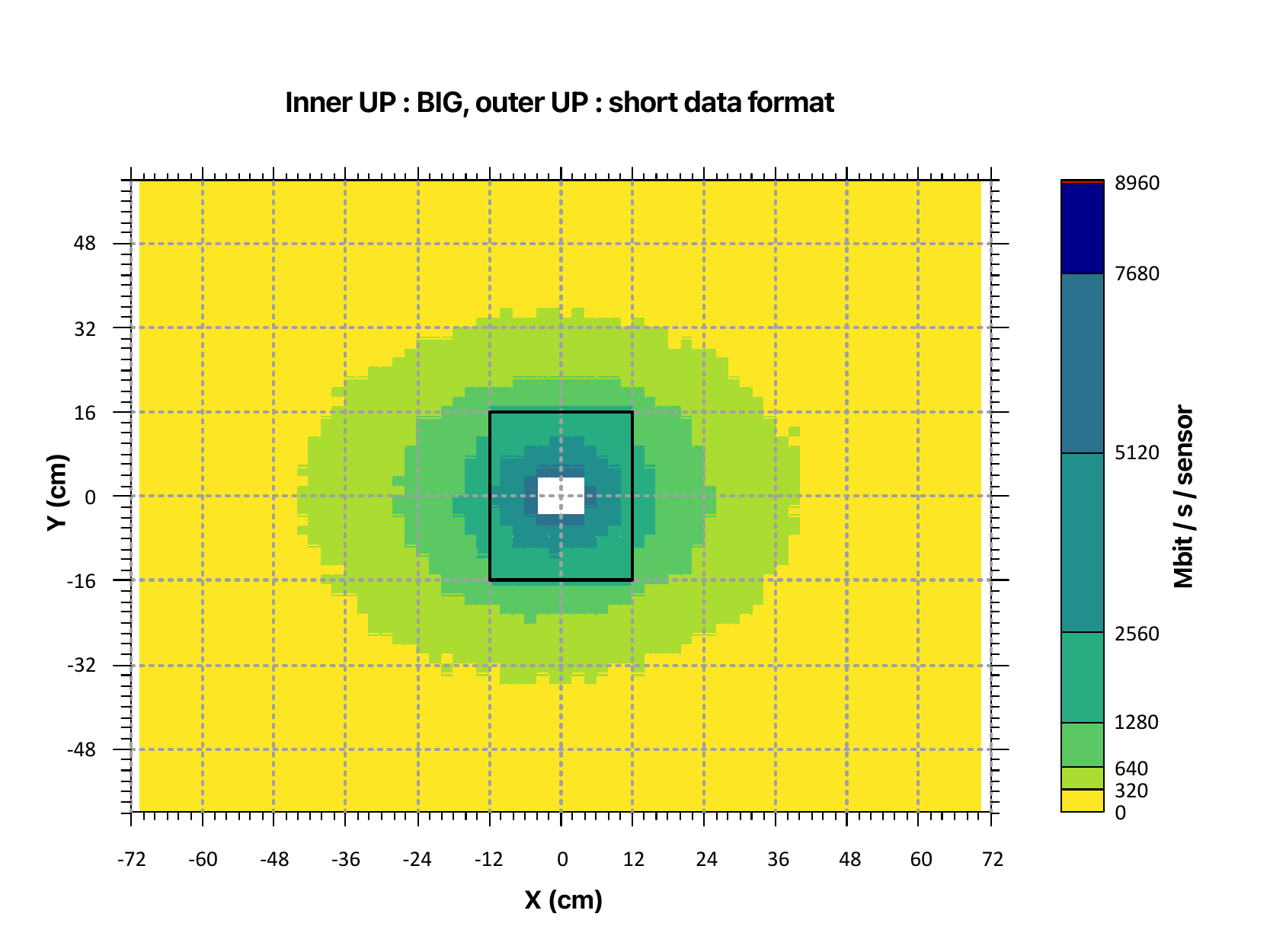}
    \caption{}
    \label{fig:compression-b}
    \end{subfigure}
    \vspace{-5pt}
    \caption{(a) Plot of the best achievable compression rate with the BXID sharing data format, compared to the 64b per hit long data format, as a function of the average hit rate. In the UP's worst case, the BXID sharing format's compression allows us to use 6 output links, within the UP specifications. At low hit rates, the short data format achieves better results. (b) Figure of the usage of the two data formats for best results. The sensors in the outer region of plane would use the short data format while the inner framed sensors would need the new compact data format.}
\end{figure}

The theoretical best achievable compression rate $\rho^*$ of the BXID sharing method, without any data losses, can be calculated, by assuming that all hits with the same timestamp are grouped under one BXID sharing header. The distribution of the number of hits per BXID can be obtained by supposing it follows a Poisson distribution. 
$\rho^*$ is an increasing function of the average number of hits per BXID and our data format is adaptative to the increasing hit rate, as can be seen in figure~\ref{fig:compression-a}. Compared to the short 32b per hit data format, the extra heading word in the BXID sharing data format reduces its compression rate at low hit rates below 2.33 hits/sensor/BXID. The usage of the compact data format should therefore only be implemented for the inner region of each of the 4 UP planes (see figure~\ref{fig:compression-b}).

\begin{figure}[htbp]
    \centering
    \begin{subfigure}[t]{0.49\textwidth}
        \centering
        \includegraphics[width=\linewidth, trim = {0 0.37cm 0 1.46cm}, clip]{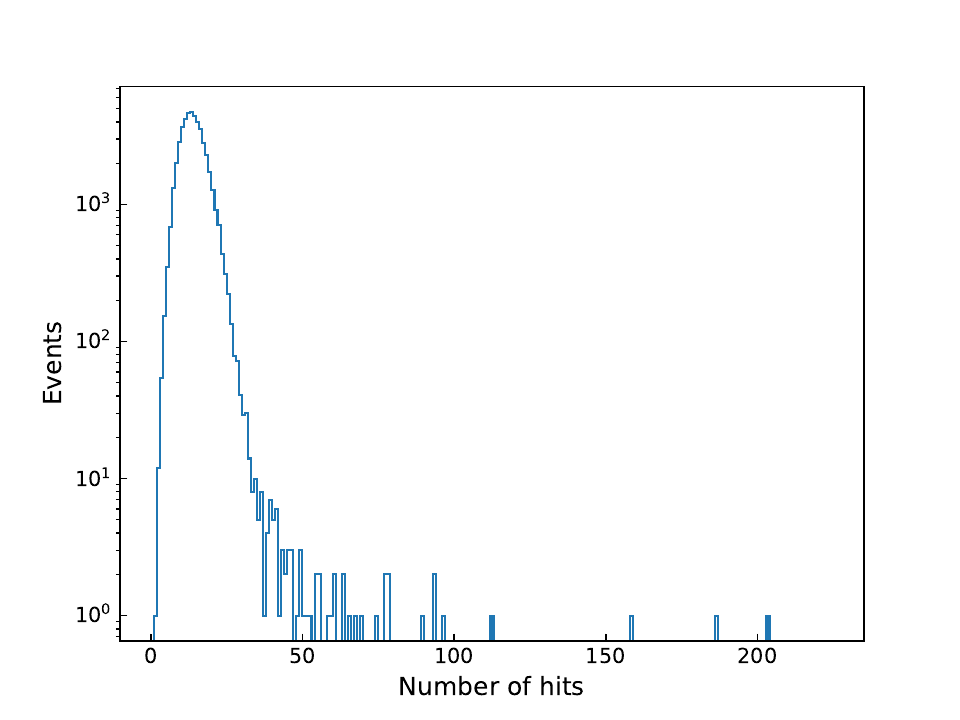}
        \caption{}
        \label{fig:hit_tot-a}
    \end{subfigure}
    \begin{subfigure}[t]{0.49\textwidth}
        \centering
        \includegraphics[width=\linewidth, trim = {0 0.37cm 0 1.46cm}, clip]{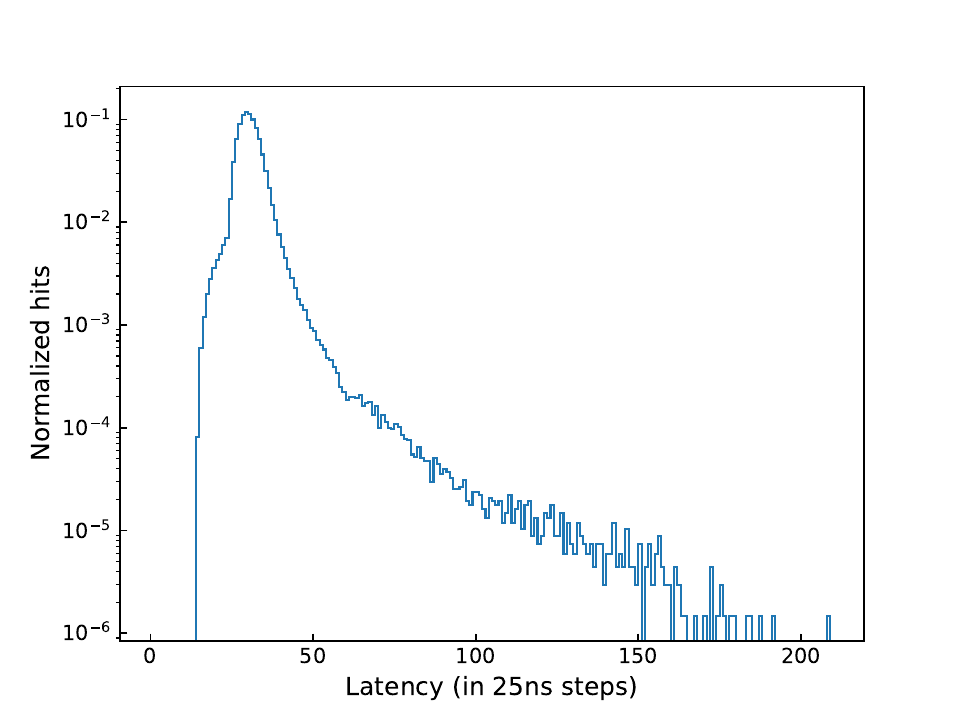}
        \caption{}
        \label{fig:hit_tot-b}
    \end{subfigure}
    \vspace{-3pt}
    \caption{(a) Histogram of the number of hits per BXID on the hottest sensor in the worst case scenario in our simulations. Hit rate bursts in p-p collisions goes up to 210 hits (b) Graph of the distribution of latency between the bunch crossing and the time of arrival of the data at the second BXID sorting step. This latency is mostly due to the ToT distribution in RadPix, following the Landau distribution of collected charges.}
\end{figure}

This theoretical limit is challenging to achieve however, as the data compression module must account for all kinds of extremes. For instance, large hits bursts in one or several successive bunch crossings (see figure \ref{fig:hit_tot-a}) can saturate the readout. Large ToT variance causes the hits with the same time of arrival to be spread in time before being regrouped (see figure \ref{fig:hit_tot-b}). The non-uniform particle distribution must also be taken into account, as the hotter End of Column (EoC) modules should not be saturated. Other challenges in the data compression module come from the strict UP constraints, which dictate low power consumption (below 200 mW/cm$^2$), small digital periphery size (below 5-10 \% of the active sensor area, ie. less than 20-40 mm$^2$ for all digital periphery components), and high detection and readout efficiency (above 99 \%).

\section{Architecture design and demonstrator}
\label{sec:arch}

\begin{figure}[htbp]
    \centering
    \includegraphics[width=0.658\linewidth]{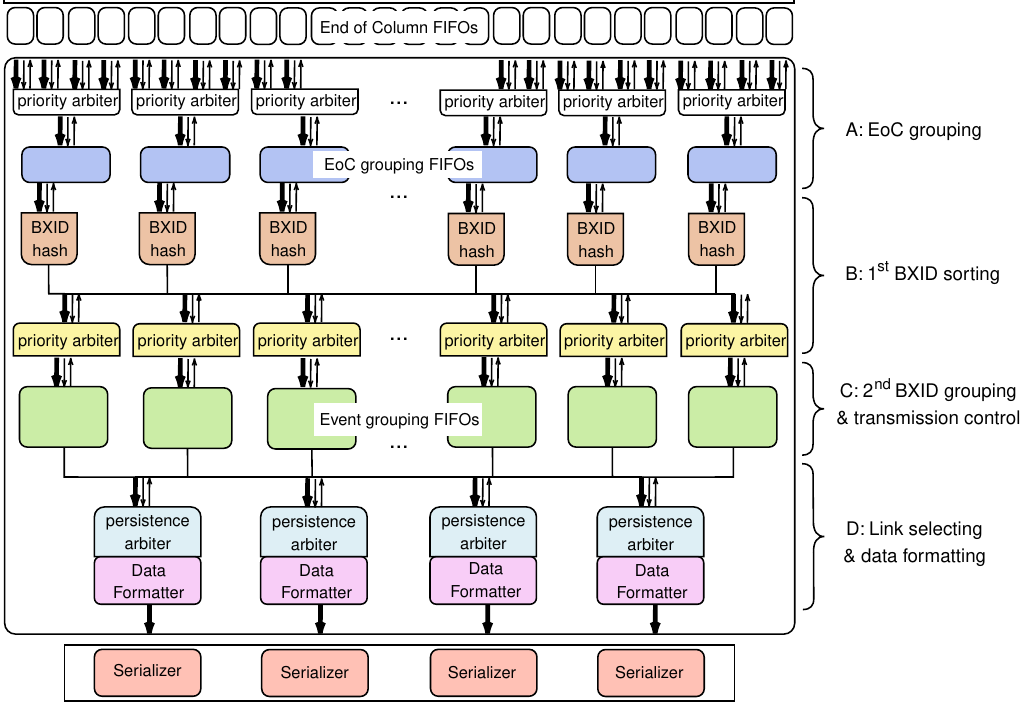}
    \vspace{-7pt}\caption{Diagram of BIG's datapath.}
    \label{fig:datapath}
\end{figure}

We propose a digital module named BIG, for BXID Grouping, that should respond to all the challenges mentioned above. Our compression method sacrifices a little bit of compression rate in order to accommodate for ToT variations and extreme hit bursts, while aiming for a small power-efficient system, at the cost of an added seventh output link at the hottest sensor for the maximum UP hit rate, therefore achieving all design requirements for UP. The BIG datapath aims to distribute the buffer resources more evenly among the peripheral circuit stages to significantly reduce their size. These steps consist first of all of an EoC grouping stage, then two BXID sorting layers, before distribution towards data formatters and serializers. A diagram of BIG's datapath can be found in figure \ref{fig:datapath}.

The first stage of our architecture consists of EoC grouping FIFOs (see A in figure \ref{fig:datapath}), dividing the number of parallel processes from 128 to 16 groups, running at \qty{80}{MHz}. This strikes a balance between creating more concurrent processing in a later stage, and working at much higher frequency at this stage. In fact, a single data processor would require us to work at a \qty{640}{MHz} frequency to read out all incoming data from the end of columns. This parallel processing can therefore divide the dynamic power consumption of this stage of BIG by a factor of 8.

The output of the EoC grouping FIFOs (see B in figure \ref{fig:datapath}) is run through parallel BXID hashing, which a round-robin arbiter then uses to assign one EoC grouping FIFOs output to one of 16 first-layer event grouping FIFOs. Reducing the number of these buffers limits the priority arbiters' and design's physical implementation's complexity. The output of the first layer of BXID sorting FIFOs then gets divided with parallel processes into more BXID grouping FIFOs (see C in figure \ref{fig:datapath}). The use of BXID hashing means that multiple BXIDs could be grouped together in one BXID grouping FIFOs, which reduces the compression rate, as BXID groups are interspersed with different BXIDs' groups in the output, but makes sure that any delay, due to a bottleneck or the large tail in ToT, or any hit-burst exceeding the allocated buffer resources wouldn't discard all hits.

\begin{figure}[htbp]
    \centering
    \begin{subfigure}[t]{0.49\textwidth}
        \centering
        \includegraphics[width=\linewidth, trim = {0.9cm 1.2cm 1.1cm 1.5cm}, clip]{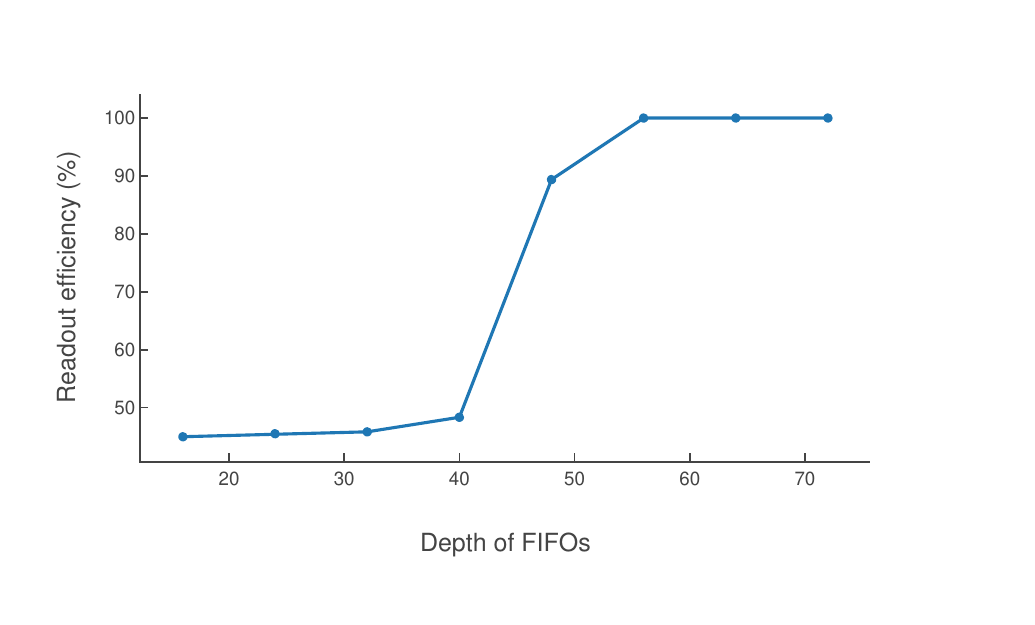}
        \caption{}
        \label{fig:eff_fifo-a}
    \end{subfigure}
    \begin{subfigure}[t]{0.49\textwidth}
        \centering
        \includegraphics[width=\linewidth, trim = {0.9cm 1.2cm 1.1cm 1.5cm}, clip]{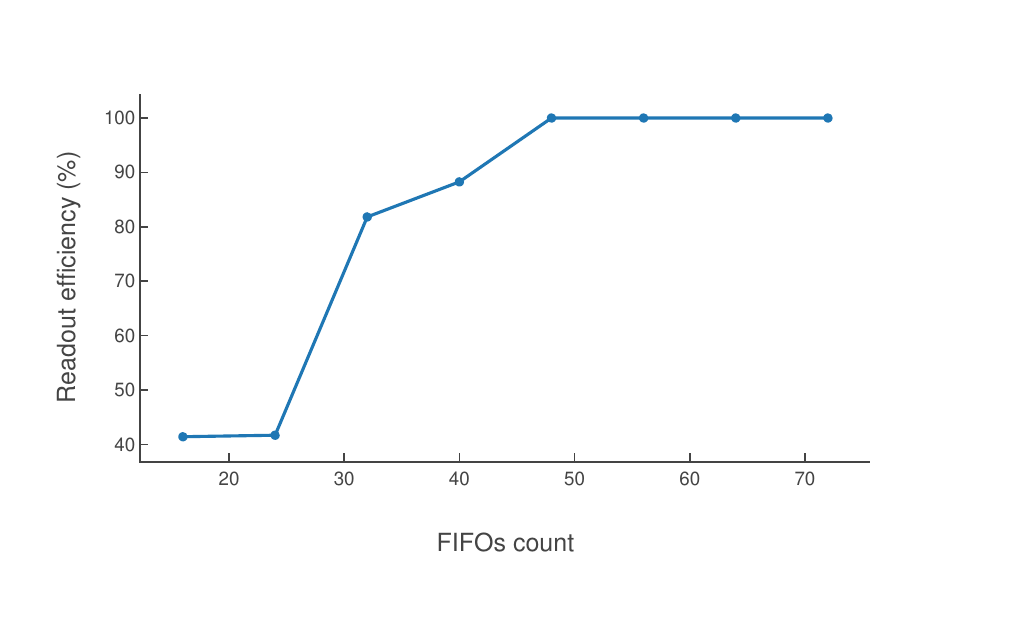}
        \caption{}
        \label{fig:eff_fifo-b}
    \end{subfigure}
    \vspace{-5pt}
    \caption{(a) Readout efficiency as a function of the 64 BXID grouping FIFOs' depth at a \qty{91.2}{MHz\per cm^2} hit rate. While slighty smaller FIFOs are possible, we optimise our FIFO implementations for power of 2 depths. (b) Readout efficiency as a function of the number of BXID grouping FIFOs with a fixed depth of 64 at a \qty{91.2}{MHz\per cm^2} hit rate. Our current hashing function necessitates the FIFOs count to be a power of 2, making our choice of 64 FIFOs the minimal functional choice. This also ensures robustness to any ToT increase.}
\end{figure}

During a defined collection window, a BXID grouping FIFO can be written into but can't be read, until the window closes at which point it can both be written into and read from until it is empty. This way, any "latecomer" data would still be written and read. This means that the number and depth of the BXID grouping FIFOs can be significantly reduced. Without this feature, 134 FIFOs of depth 64 would be needed to have 0.01 \% readout efficiency losses at the maximum hit rate in UP, while our design only requires 64 FIFOs of the same depth to have less than 0.0005~\% efficiency losses at the readout level, according to our simulations (see figures \ref{fig:eff_fifo-a} and \ref{fig:eff_fifo-b}). It should be noted that hits are still programmed to be deleted when a bottleneck is created at the EoC grouping level, but due to the even distribution of FIFO occupancy achieved by BIG, this is only used in our most extreme hit rate cases exceeding $\approx$ 150 hits in a single BXID.

While the current design has been tuned for the RadPix front-end, which has a 500 ns average ToT, the tuning of 
the transmission delay can allow our design to be used for much longer time responses while keeping the number and depths of the BXID sorting buffers minimized 
for average ToT up to $1.5$ \textmu s. Our design can read hit rates up to $93$ MHz/cm$^2$ for the fast shaping achieved by RadPix's front-end.

When the collection window is over, the event grouping FIFOs' outputs become available to the data formatters (see D in figure \ref{fig:datapath}). Data formatters give priority to the oldest available FIFOs. When a data formatter is assigned to an event grouping FIFO, this assignment persists as long as the FIFO isn't empty, and no other data formatter can read the output of this FIFO. This ensures that the BXID sharing data stream goes out of a single output link and can be decoded later. The data formatters output is then sent to the scrambler and serializer out of the chip.

Behavioural simulations and testbench simulations of our RTL show our architecture could withstand the UP required 91.2 MHz/cm$^2$ with less than 0.0001 \% losses caused by the datapath taking too much time or having bottlenecks preventing new inputs. At this hitrate, with RadPix's front-end, the detector and readout efficiency exceeds 99.6 \%. The losses would mostly be at the front-end level, with new hits arriving in pixels still going through their previous particle hit response and therefore being rejected.

\begin{figure}[htbp]
    \centering
    \includegraphics[width=0.65\linewidth]{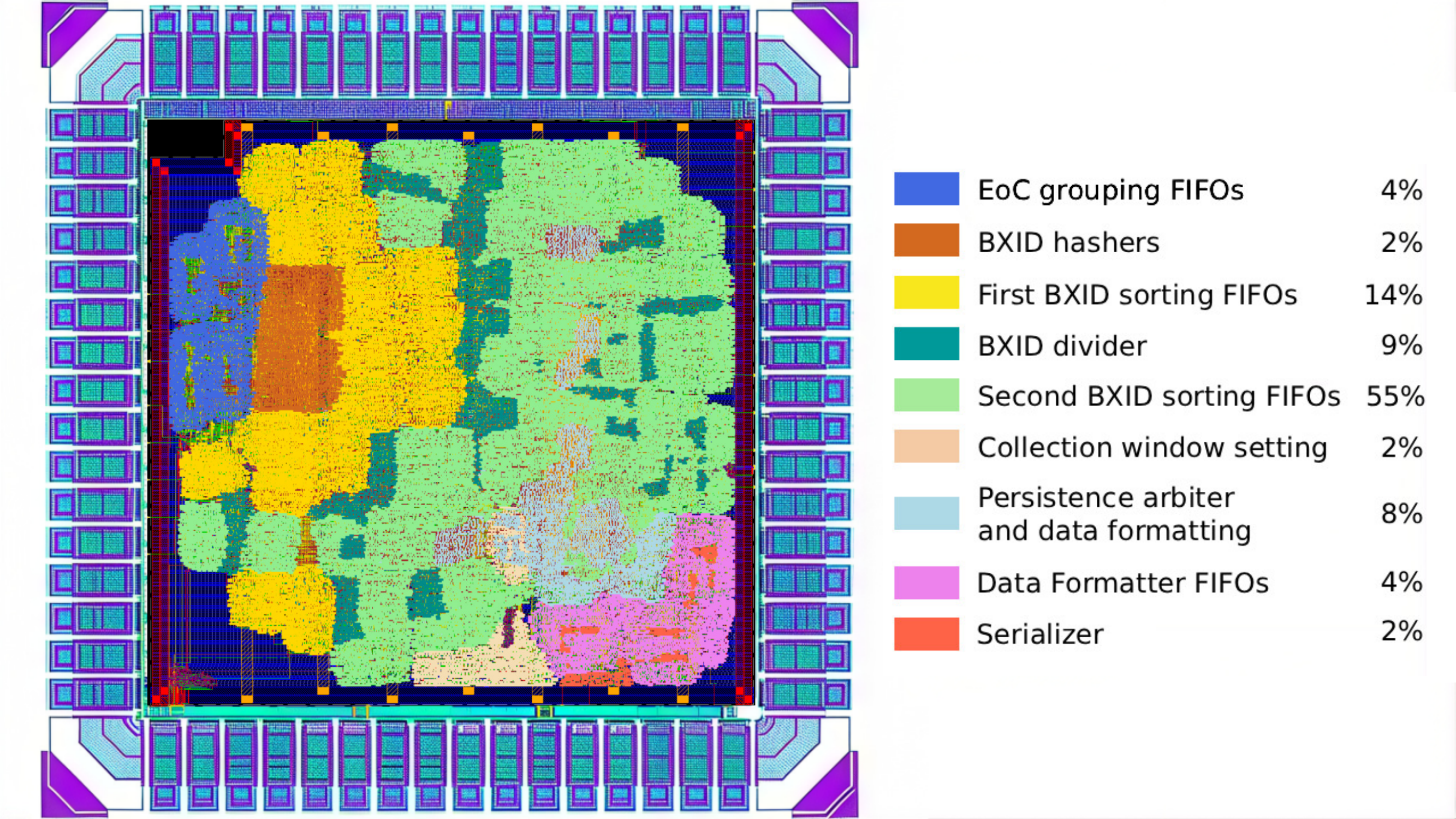}
    \vspace{-4pt}\caption{Layout of BIG's different blocks. Although they have been considerably reduced, the event grouping FIFOs take up half the digital space, highlighting the importance of our optimisation efforts. The digital space proportion occupied by each block is indicated to the right.}
    \label{fig:big_layout}
\end{figure}

We have submitted a prototype for BIG in the LF150 technology node. The chiplet is representative of the full chip's datapath, shrinked to handle the hottest quarter sensor input. The digital surface of our submission is inferior to $2.67~\text{mm}^2$, and it should scale better than linearly according to our design tools, going up to more or less $7~\text{mm}^2$ for a full chip, which should fit with the rest of the digital periphery with further efforts. Our buffer size optimisations are necessary, as the event grouping FIFOs take up most of the digital space, as can be seen in figure \ref{fig:big_layout}. While the chip congestion is minimal, our FIFO occupancy studies show that a bottleneck could be created at the EoC grouping FIFOs with extreme hit bursts. Power consumption will be evaluated on the physical implementation of our chip with realistic input. At a 20\% toggle rate, it is estimated to be at 270 mW for the full size chip.

\section{Summary and outlook}
\label{sec:conc}

We have developed the first demonstrator of an event sorting compression method for high-rate monolithic CMOS trackers. This architecture will allow us to meet the design requirements of UP in LHCb's Run 5. The test bench of our prototype will allow us to validate our method.

While this paper has focused on the implementation of the BIG module for the RadPix front-end specifications, the architecture could be adapted to any other MAPS candidate for the UP central region, thanks to the configurable nature of all submodules. Our behavioural simulations suggest some slight optimisations could still be brought to the designed architecture, which will be implemented for the final chip. Further studies are also still needed to check whether BXID sharing will be needed for heavy ion collisions where the hit rate per event is much higher but the bunch crossing frequency is a lot smaller.


\bibliographystyle{JHEP}
\bibliography{biblio.bib}






\end{document}